%% file: main.tex
\documentclass[final]{l4dc2027}

\usepackage{graphicx} 
\usepackage{xcolor}

\title[Learning Disturbance-Rejecting Controllers from Closed-Loop Data]{Learning Disturbance-Rejecting Controllers \\ from Closed-Loop Data}
\usepackage{amsmath,amsfonts,amssymb}
\usepackage{tikz}
\usepackage{times}
\usepackage{appendix}
\newtheorem{assumption}{Assumption}
\input{macro}

\coltauthor{\Name{Jingwei Hu} \Email{jingwei.hu@it.uu.se}\\
\Name{Dave Zachariah} \Email{dave.zachariah@it.uu.se}\\
\Name{Petre Stoica} \Email{ps@it.uu.se}\\
\Name{Torbjörn Wigren} \Email{torbjorn.wigren@it.uu.se}\\
\addr Dept. Information Technology, Uppsala University
}

\begin{document}

\maketitle

\begin{abstract}%
Owing to their simplicity and robustness, proportional–integral–derivative (PID) controllers dominate industrial process control. Retuning the feedback loop to better reject disturbances is challenging and entails a trade-off between performance and robustness. We propose a complementary controller that learns how to reject measurable disturbances, leaving the in-service feedback controller unchanged. It optimizes an uncertainty-aware receding-horizon cost built on direct multi-step predictors of the control error. The predictors are estimated consistently from closed-loop data during operation through constrained probing, which generates valid instrumental variables while limiting the impact on control performance. Assuming a stable nominal feedback loop, we show that  the closed-loop state remains mean-square bounded throughout learning and disturbance rejection.
\end{abstract}


\section{Introduction}

Proportional--integral--derivative (PID) controllers are widely used in industrial process control. Tuning them requires striking a trade-off between performance and robustness \citep{astrom2005advanced,garpinger2014performance}. When available, measurements of disturbances provide additional information that can help improve both. This can be achieved by supplementing the output from a feedback controller with a \emph{complementary} control signal that rejects the measured disturbance \citep{guzman2024tuning}. 

Classical feedforward design relies on models of both the disturbance and control paths, but even with exact models, ideal disturbance rejection may not be achievable with a causal compensator. A feedforward compensator can also be tuned directly from data. Using a method based on virtual reference feedback tuning, \citet{jeng2018data} tune the feedback PID controller and the feedforward compensator from responses to changes in the set point and the measured disturbance, respectively. \citet{takano2021iterative} use spectral analysis of closed-loop data to estimate the gradient of the output variance and iteratively update both the feedback and feedforward parameters. Both approaches avoid the need for a prior plant model, but rely on variations in external signals or controller settings to obtain informative data. Generating such data can degrade closed-loop performance in an uncontrolled way during routine operation.

This paper offers an alternative data-driven approach and the following contributions:
\begin{itemize}
    \item A data-driven complementary controller that uses disturbance measurements and learns to reduce the overall control errors, while retaining the existing feedback controller.
    \item A method for consistent estimation of direct multi-step predictors from closed-loop data using valid instrumental variables generated under a constrained probing.
    \item A stability analysis establishing mean-square boundedness of the data-driven closed-loop system throughout learning.
\end{itemize}

\textit{Notation.} $q$ denotes the forward shift operator, $q\,x_\ts = x_{\ts+1}$, and transfer function operators are written in $q^{-1}$. We write $x_{a:b}$ for the sequence $x_a,\dots,x_b$, $\ex_\ts[\cdot]:=\ex[\cdot\mid\Fm_\ts]$ and $\cov_\ts[\cdot]$ for the corresponding conditional variance, with filtration $\Fm_\ts$ defined in Section~\ref{sec:problem}.


\section{Problem formulation}
\label{sec:problem}
We consider a discrete-time single-input single-output (SISO) linear time-invariant (LTI) system subject to a measurable disturbance $\w_\ts$. The output of the system is modeled as:
\begin{equation}\label{eq:system}
    \y_\ts = G(q)(\ctrout_\ts + \comp_\ts) +   H(q)\e_\ts + P(q)\w_\ts,
\end{equation}
where $G$, $P$, and $H$ are \emph{unknown} transfer functions. The input signal 
$\ctrout_\ts$ is obtained from a known linear feedback controller
\begin{equation}\label{eq:feedback-law}
        \ctrout_\ts = K(q)(\re_\ts-\y_\ts)
\end{equation}
that renders the unforced closed-loop dynamics exponentially stable, typically a PI or PID controller that has been tuned by users and is to be kept in operation.  The \emph{complementary} input signal $\comp_\ts$  added to $\ctrout_\ts$ in \eqref{eq:system} uses measurements of the disturbance $\w_\ts$ in addition to the output $\y_\ts$ and set-point $\re_\ts$.

\begin{assumption}\label{as:signals}
The noise $\e_\ts$ is zero-mean white noise with finite variance. The measured disturbance $\w_\ts$ has finite second moments and is independent of $\e_\ts$. 
\end{assumption}

Our goal is to design a bounded control signal $\comp_\ts$ that \emph{rejects} the measured disturbance $\w_{\ts}$ so as to minimize a prescribed measure of the control error, which can be written as:
\begin{equation}\label{eq:ctrerr}
    \ctrerr_\ts := \re_\ts - \y_\ts = S\re_{\ts} -SG\comp_{\ts} - SP\w_{\ts} - SH\e_{\ts}, \;\text{where}\quad S:= \frac{1}{1+G K},
\end{equation}
while maintaining \emph{stability} of the closed-loop system. The feedback controller \eqref{eq:feedback-law}
attenuates all terms through the sensitivity function $S$, with an unknown bandwidth. An ideal rejection of the disturbance-induced term in \eqref{eq:ctrerr}, i.e., $\comp_\ts=-\tfrac{P}{G}\w_\ts$, would require the unknown $G$ and $P$ (and may still be unrealizable) \citep{guzman2024tuning}. Therefore $\comp_\ts$ must also \emph{probe} the unknown system dynamics in order to learn how to reject the disturbance from closed-loop data available, which generate the filtration defined by:
\[
\Fm_\ts :=\sigma\left(\re_{1:\ts},  \ctrerr_{1:\ts},\,\w_{1:\ts},\,\comp_{0:\ts-1}\right).
\]
For simplicity, we will consider a constant set-point, which can be relaxed at the expense of additional excitation conditions or modeling assumptions for $\re_\ts$.

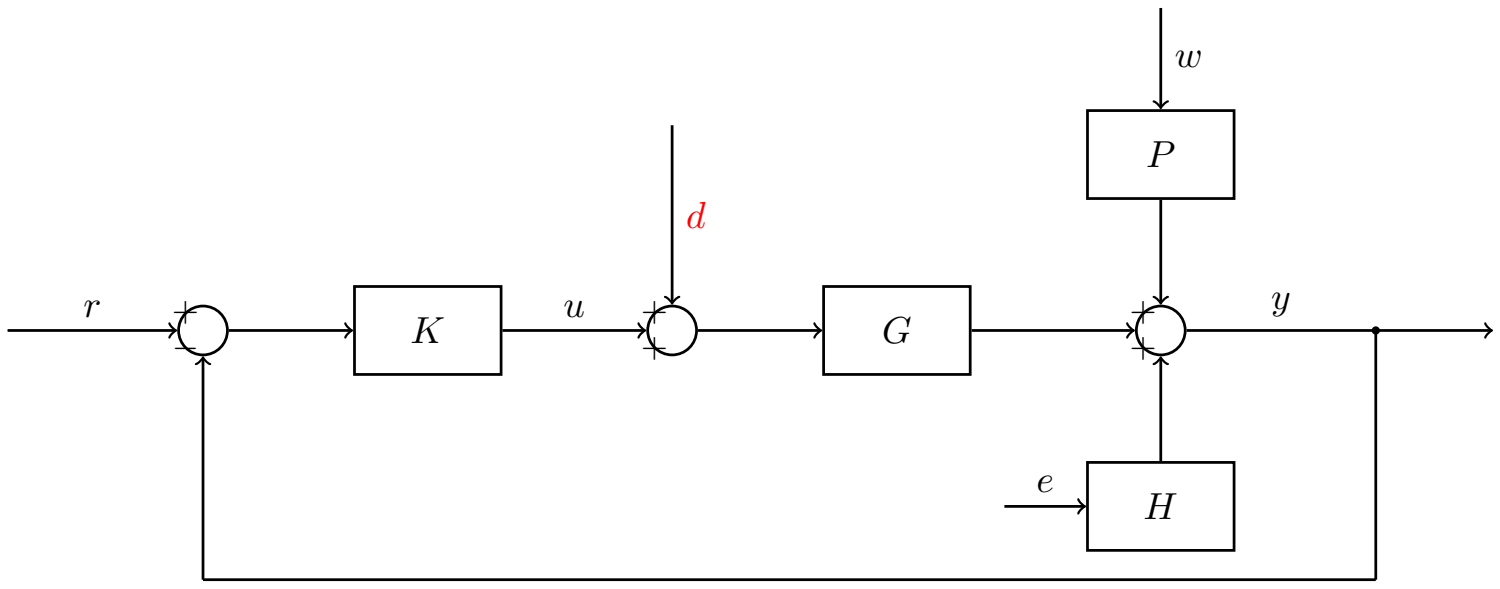
\begin{figure}
    \centering
\resizebox{0.65\linewidth}{!}{%
  \input{blockdiagram}%
}
    \caption{The nominal feedback system in \eqref{eq:system}  and \eqref{eq:feedback-law}. A complementary input signal $\comp_\ts$ is designed to learn how to reject the measured disturbance signal $\w_{\ts}$ and reduce the overall control errors.}
    \label{fig:block}
    \vspace{-1.5em}
\end{figure}

\section{Method}\label{sec:method}

We design $\comp_\ts$ with the aim of reducing future control errors, using the measurements in $\Fm_\ts$.
Using a receding-horizon approach, we seek at time $\ts$ a future input sequence $D_\ts:= \begin{bmatrix}
    \comp_\ts&
    \dots&
    \comp_{\ts+\horizon-1}
\end{bmatrix}^\top$ 
with an associated control cost:
\begin{equation}\label{eq:cost}
\cost_\ts(D_\ts) := \sum^\horizon_{\ks=1}
\ex_{\ts}\big[ \ctrerr_{\ts+\ks}^2\big] \;,\;\text{where}\quad |\comp_{\ts+i}|\le\dmax,\;i=0,\dots,\horizon-1
\end{equation}
and $\dmax$ is a user-specified limit. Only the first element of the sequence, $\comp_{\ts}$, is implemented and a new sequence is computed at time $\ts+1$ based on $\Fm_{\ts+1}$. Instead of identifying $G$, $P$ and $H$ in \eqref{eq:ctrerr}, we turn to predicting the future control errors $\ctrerr_{\ts+\ks}$ directly and designing $\comp_\ts$ to reduce the control cost \eqref{eq:cost} while probing the unknown system dynamics.

Using \eqref{eq:ctrerr}, a future control error can be written as
\begin{equation}\label{eq:predictor}
\ctrerr_{\ts+\ks}=\regressor_{\ts,\ks}^{\top}\para_\ks+\prederr_{\ts,\ks}, \quad
\regressor_{\ts,\ks}
:= \begin{bmatrix} 1 &
\ctrerr_{1:\ts}&
\comp_{0:\ts-1}&
\w_{1:\ts}&
\comp_{\ts:\ts+\ks-1}
\end{bmatrix}^\top, 
\end{equation}
for all $k=1, \dots, \horizon$, where $\prederr_{\ts,\ks}$ is the $k$-step prediction error for some vector $\para_\ks$. Inserting \eqref{eq:predictor} into \eqref{eq:cost} renders the cost \emph{quadratic} in $D_\ts$. Therefore a minimizing $D_{\ts}$ is readily found by solving a quadratic program with linear constraints. For practical use, the signal histories are truncated to finite windows of lengths $n_\ctrerr$, $n_\comp$ and $n_\w$, chosen as the upper bounds on the model orders, so that $\regressor_{\ts,\ks}$ is a linear regressor vector of fixed dimension and $\para_\ks$ is a parameter vector to be identified. 
\begin{assumption}\label{as:predictor}
For each \(\ks=1,\ldots,\horizon\), the $\ks$-step prediction error can be expressed as
\[
\ctrerr_{\ts+\ks}-\regressor_{\ts,\ks}^{\top}\para_\ks
=\sum_{j=1}^{\ks}a_{j,\ks}\e_{\ts+j}+\sum_{j=1}^{\ks}b_{j,\ks}
\left(\w_{\ts+j}-\ex_\ts[\w_{\ts+j}]\right).
\]
for some coefficients \(a_{j,\ks}\), and \(b_{j,\ks}\). 
\end{assumption}

That is, given the past signals and the planned complementary inputs, the only sources of error in the $\ks$-step prediction are the noise samples and the unpredictable parts of the measured disturbance that occur after time $\ts$.

\begin{remark}
 Assumption \ref{as:predictor} treats the history representation as exact. More generally, \citet{ljung1992asymptotic} show that the truncation bias of an ARX approximation vanishes as its order increases, even when the transfer function is nonrational.
\end{remark}

\subsection{Complementary control law with constrained probing}\label{sec:exploration}

To design the \emph{probing} properties of $\comp_{\ts}$, let  $D_\ts^\star$ denote a minimizer of \eqref{eq:cost} whose first element is $\comp_\ts^\star=s_D^\top D_\ts^\star$, with $s_D:=\begin{bmatrix}
    1&0&\cdots&0
\end{bmatrix}^\top$. This sequence has a (minimal) control cost $\cost_\ts^\star:=\cost_{\ts}(D_\ts^\star) > 0$. We now define a probing radius $\delta_\ts$ as the largest perturbation of $\comp_\ts^\star$ that increases the control cost by no more than a user-defined tolerance $\tau \geq 0$. That is, 
\begin{equation*}
\delta_\ts := \max_{\delta\ge0}\: \delta \quad 
\text{subject to}\quad \cost_\ts(D_t^\star\pm s_D\delta)
\le(1+\tau)\cost_\ts^\star.
\end{equation*}
Let $\dot{\cost}_\ts:=s_D^\top\nabla\cost_\ts(D_\ts^\star)$ denote the directional derivative of the quadratic cost along $s_D$ and $\ddot{\cost}_\ts:=s_D^\top\nabla^2\cost_\ts\, s_D>0$. Note $\dot{\cost}_\ts\neq0$ is possible when an input constraint in \eqref{eq:cost} is active. Then
\[
\cost_\ts(D_\ts^\star\pm s_D\delta) =
\cost_\ts^\star\pm \dot{\cost}_\ts \delta+\tfrac12 \ddot{\cost}_\ts \delta^2,
\]
and the maximizing $\delta$ has a closed-form expression:
\begin{equation}\label{eq:radius}
\delta_\ts  \equiv \frac{\sqrt{\dot{\cost}_\ts^2+2\ddot{\cost}_\ts \tau\cost_\ts^\star}-|\dot{\cost}_\ts|}{\ddot{\cost}_\ts}.
\end{equation}
Using the probing radius, we define the \emph{complementary control law} as
\begin{equation}
\label{eq:probing}
\comp_\ts=
\begin{cases}
\max\{-\dmax,\,\comp_\ts^\star-\delta_\ts\},&\text{with probability }p,\\
\min\{\dmax,\,\comp_\ts^\star+\delta_\ts\},&\text{with probability }1-p,
\end{cases}
\end{equation}
drawn independently of all other signals;  we use $p=0.5$ by default. Since the radius $\delta_\ts$ is strictly positive, we have that $\cov_\ts[\comp_\ts] >0$. The complementary input thus contains a persistently exciting component whose effect on the control cost is limited by $\tau$ (and by $\dmax$). Setting the probing tolerance $\tau = \infty$ turns $\comp_\ts$ into a pure probing signal.

\subsection{Multi-step predictors from closed-loop data}\label{sec:multistep}

Identifying $\para_{\ks}$ from past closed-loop data yields the desired predictor of the control error $\ctrerr_{\ts + \ks}$. However, for $j\geq 1$, the input  $\comp_{\ts+j}$ in the regressor is computed at time  $\ts+j$ using $\ctrerr_{\ts+1:\ts+j}$ and $\w_{\ts+1:\ts+j}$. These signals contain the noise samples and disturbance innovations that make up the $k$-step prediction error (Assumption \ref{as:predictor}) so that $\comp_{\ts+j}$ and $\prederr_{\ts,\ks}$ are correlated. Thus $\ex[\phi_{\ts,k} \prederr_{\ts,\ks}] \neq 0$, which renders the least-squares (LS) method inconsistent and motivates the use of an instrumental variables (IV) method \citep{ljung1998system,forssell1999closed,soderstrom2002instrumental}.

Using \eqref{eq:probing}, we consider the following zero-mean variable
\begin{equation}\label{eq:conditional-centering}
\compiv_\ts := \comp_\ts - \ex_\ts[\comp_\ts] = \comp_\ts - \big(p\max\{-\dmax,\,\comp_\ts^\star-\delta_\ts\} + (1-p) \min\{\dmax,\,\comp_\ts^\star+\delta_\ts\}\big)\end{equation}
and define the \emph{instrument vector} $\instrument_{\ts,\ks}$ for $\regressor_{\ts,\ks}$ as
\begin{equation}\label{eq:instrument-full}
    \instrument_{\ts,\ks} = [
        \underbrace{1 \quad \ctrerr_{1:\ts}\quad\comp_{0:\ts-1}\quad\w_{1:\ts}}_{\history^\top_{\ts,\ks}}\quad \compiv_{\ts:\ts+\ks-1}
    ]^\top,
\end{equation}
where $\history_{\ts,\ks}$ collects the available history and is $\Fm_\ts$ measurable. The instrument thus coincides with the regressor in \eqref{eq:predictor} except that the future inputs are replaced by their centered versions. 


\begin{lemma}[Valid instruments]\label{lem:iv}
Under Assumptions~\ref{as:signals} and ~\ref{as:predictor}, for every $\ks=1,\dots,\horizon$:
\begin{enumerate}
\item[(i)] $\ex[\instrument_{\ts,\ks}\prederr_{\ts,\ks}]=0$
\item[(ii)] the cross moment has the block upper-triangular structure
\begin{equation}\label{eq:cross-moment}
    \ex[\instrument_{\ts,\ks}\regressor_{\ts,\ks}^\top] =\begin{bmatrix}
        \ex[\history_{\ts,\ks}\history_{\ts,\ks}^\top]&*&\cdots&*\\
        0&\ex[\cov_\ts[\comp_{\ts}]]&\cdots&*\\
        \vdots&&\ddots&\vdots\\
        0&0&\cdots&\ex[\cov_{\ts+\ks-1}[\comp_{\ts+\ks-1}]]       
    \end{bmatrix},
\end{equation}
which is nonsingular whenever $\ex[\history_{\ts,\ks}\history_{\ts,\ks}^\top]\succ0$.
\end{enumerate}
\end{lemma}

\begin{proof}
By Assumption \ref{as:predictor}, we have
\begin{equation}\label{eq:orth-history}
    \ex_\ts[\prederr_{\ts,\ks}] = 0,\qquad \ex[\history_{\ts,\ks}\prederr_{\ts,\ks}]=\ex[\history_{\ts,\ks}\ex_\ts[\prederr_{\ts,\ks}]] = 0
\end{equation}
Conditional centering \eqref{eq:conditional-centering} and the randomization therefore yields
\begin{equation}
\label{eq:orth-iv-input}
\ex_{\ts+j}[\compiv_{\ts+j}\prederr_{\ts,\ks}]
=\ex_{\ts+j}[\comp_{\ts+j}\prederr_{\ts,\ks}]
-\ex_{\ts+j}[\comp_{\ts+j}]\,
 \ex_{\ts+j}[\prederr_{\ts,\ks}]=0,
 \end{equation}
 for $j=0,\dots,\ks-1$. Hence \(\ex[\compiv_{\ts+j}\prederr_{\ts,\ks}]=0\). Together, \eqref{eq:orth-history} and \eqref{eq:orth-iv-input} gives the orthogonality condition:
\begin{equation}\label{eq:orthognality}
\ex[\instrument_{\ts,\ks}\prederr_{\ts,\ks}] = 0.
\end{equation}
For (ii), note that $\history_{\ts,\ks}$ and $\comp_{\ts+j}$, $j<i$, are $\Fm_{\ts+i}$-measurable and $\ex_{\ts+i}[\compiv_{\ts+i}]=0$, so that $\ex[\compiv_{\ts+i}\history_{\ts,\ks}^\top]=0$ and $\ex[\compiv_{\ts+i}\comp_{\ts+j}]=0$, while $\ex[\compiv_{\ts+i}\comp_{\ts+i}]=\ex[\cov_{\ts+i}[\comp_{\ts+i}]]>0$ by \eqref{eq:probing}. A block-triangular matrix with nonsingular diagonal blocks is nonsingular.
\end{proof}

Lemma~\ref{lem:iv} implies that $\para_\ks$ is the unique solution of the moment equation $\ex[\instrument_{\ts,\ks}(\ctrerr_{\ts+\ks}-\regressor_{\ts,\ks}^\top\para_\ks)]=0$. Its sample counterpart is the IV estimate
\begin{equation}\label{eq:iv-estimate}
\paraest_{\ks,N}=\left[\sum_{\ts=1}^{N}\instrument_{\ts,\ks}\regressor_{\ts,\ks}^\top\right]^{-1}\sum_{\ts=1}^{N}\instrument_{\ts,\ks}\ctrerr_{\ts+\ks},
\end{equation}
which is consistent under standard laws of large numbers for the closed-loop signals \citep{soderstrom2002instrumental,hansen2022econometrics}. Note that random probing is necessary for identifiability: without it  $\cov_{\ts}[\comp_{\ts}]=0$ and the future-input blocks of \eqref{eq:cross-moment} vanish.

\begin{remark}
An alternative approach is to identify a one-step model for the dynamics in \eqref{eq:ctrerr} and roll it out over $\ks$ steps. While it requires fewer parameters, the approach has three drawbacks in our setting: the roll-out requires future values of $\w$ and hence a separate disturbance model; the $\ks$-step parameters depend nonlinearly on the one-step parameters, so their means and covariances are not readily available in closed form; and model errors compound over the horizon \citep{kohler2022state,somalwar2025learning}. Direct predictors avoid these drawbacks at the price of estimating one parameter vector $\para_{\ks}$ per step $\ks$.

\end{remark}

\subsection{Estimation errors and control objective}\label{sec:covariance}

Each term in the control cost in \eqref{eq:cost} can be expressed as $\ex_\ts\big[ \ctrerr_{\ts+\ks}^2\big] =\ex_\ts[(\regressor_{\ts,\ks}^\top\para_\ks)^2] + \ex_\ts[\prederr_{\ts,\ks}^2]$ using \eqref{eq:predictor}, where the second term is independent of $D_\ts$. Since we have an IV estimate $\paraest_\ks$ in \eqref{eq:iv-estimate}, we modify the control cost to take into account its errors as characterized by the error covariance matrix $\paracov_{\ks}$.

At each step $\ts$, the moment function of $\para_\ks$ and its Jacobian are:
\begin{equation}
    \moment_{\ts,\ks}(\para_{\ks}) := \instrument_{\ts,\ks}(\ctrerr_{\ts+\ks} - \regressor_{\ts,\ks}^\top\para_{\ks}) 
,\quad
    F_{\ts,\ks} :=\frac{\partial \moment_{\ts,\ks}}{\partial\para_\ks^\top}= -\instrument_{\ts,\ks}\regressor_{\ts,\ks}^\top.
\end{equation}
The IV estimator is a generalized method of moments estimator (GMM), whose asymptotic covariance takes the sandwich form \citep{hansen2018generalized}:
\begin{equation}\label{eq:gmm}
\Sigma_\ks = S_\ks V_k S_{\ks}^{\top},\quad S_\ks:=\ex[F_{\ts,\ks}]^{-1},\quad V_k
=
\lim_{N\to\infty}
\frac1N
\ex\left[
\left(\sum_{\ts=1}^{N}\moment_{\ts,\ks}(\para_\ks^\star)\right)
\left(\sum_{\ts=1}^{N}\moment_{\ts,\ks}(\para_\ks^\star)\right)^\top
\right]
\end{equation}
where $S_\ks$ is the inverse of expected Jacobian, $V_\ks$ is the long-run covariance of the moment function and $\para_\ks^\star$ are the true parameters.

With $N$ completed $\ks$-step samples, we the estimate parameter covariance as 
\begin{equation}
\label{eq:paracov_approx}
\paracov_\ks\simeq \widehat{\Sigma}_\ks/N
\end{equation}
using the sample counterpart of \eqref{eq:gmm}. The inverse of the accumulated Jacobian is updated recursively via the Sherman--Morrison formula \citep{soderstrom2002instrumental}, while the long-run covariance is estimated using the Bartlett-weighted heteroskedasticity- and autocorrelation-consistent (HAC) estimator~\citep{newey1986simple} which ensures positive semi-definiteness in finite samples.\footnote{That is, $\hat V_{\ks} = \sum_{\ts=1}^N \hat\moment_{\ts,\ks}\hat\moment_{\ts,\ks}^\top + \sum_{\ell = 1}^{\min\{L,N-1\}}\Big(1-\frac{\ell}{L+1}\Big)\sum_{\ts=\ell+1}^N (\hat{\moment}_{\ts,\ks}\hat{\moment}_{\ts-\ell,\ks}^\top+\hat{\moment}_{\ts-\ell,\ks}\hat{\moment}_{\ts,\ks}^\top)  $}



Moreover, $\moment_{\ts-\ell,\ks}(\para_\ks^\star)$ is $\Fm_\ts$-measurable when $\ell\ge\ks$, whereas $\ex_\ts[\moment_{\ts,\ks}(\para_\ks^\star)]=\ex_\ts[\instrument_{\ts,\ks}\prederr_{\ts,\ks}]=0$ by \eqref{eq:orth-history} and \eqref{eq:orth-iv-input}. Hence, by the tower property,
\[
\ex[
\moment_{\ts,\ks}(\para_\ks^\star)\moment_{\ts-\ell,\ks}(\para_\ks^\star)^\top]=\ex\!\left[
  \ex_\ts\!\left[
    \moment_{\ts,\ks}(\para_\ks^\star)\right]\,\moment_{\ts-\ell,\ks}(\para_\ks^\star)^\top
  \right] = 0,\qquad \ell\ge \ks.
\]
We therefore choose a common bandwidth \(L\ge \horizon-1\) to cover the potentially nonzero autocovariances across all prediction horizons. 

We can now formulate a control cost that takes this estimation error into account, replacing 
$\ex_\ts[(\regressor_{\ts,\ks}^\top\para_\ks)^2]$ by 
$(\regressor_{\ts,\ks}^\top\paraest_\ks)^2 + \regressor_{\ts,\ks}^\top \paracov_\ks \regressor_{\ts,\ks}$, where the the second term penalizes candidate inputs for which the predictors are uncertain, and thereby balances parameter uncertainty against control performance \citep{chiuso2025harnessing}. The modified quadratic control cost is correspondingly:
\begin{equation}\label{eq:cost-modified}
\widetilde{\cost}_\ts(D_\ts) := \sum^\horizon_{\ks=1} \left[
(\regressor_{\ts,\ks}^\top\paraest_\ks)^2 + \regressor_{\ts,\ks}^\top \paracov_\ks \regressor_{\ts,\ks} \right] > 0.
\end{equation}
In the implementation, $\widetilde\cost_\ts$ replaces $\cost_\ts$ both in the minimization and in the probing radius of Section~\ref{sec:exploration}.

\section{Stability analysis}\label{sec:stability}

The complementary control signal $\comp_\ts$ in \eqref{eq:probing} is computed using the past control errors through predictors that are re-estimated online. It therefore closes an additional, time-varying loop around the nominal feedback loop and, unlike classical feedforward, may affect closed-loop stability. In this section we provide two guarantees: a \emph{safety} guarantee that holds throughout learning, and a \emph{performance} guarantee for the limiting case of exact predictors.

For the analysis, we assume that the closed loop \eqref{eq:system}--\eqref{eq:feedback-law} admits a finite-dimensional state-space realization
\begin{equation}\label{eq:ss}
    \state_{\ts+1}=F\state_\ts+\beta \comp_\ts+\gamma\,\tilde\e_{\ts+1},\qquad \tilde\e_{\ts+1}:=\begin{bmatrix}
        \e_{\ts+1}\\
        \w_{\ts+1}
    \end{bmatrix},
\end{equation}
where $F$ is the state-transition matrix of the original feedback loop ($\comp_\ts \equiv0$) and is Schur stable, and where $\state_\ts$ contains the signal histories used by the predictors, so that it is $\Fm_\ts$-measurable. For notational simplicity, we take $\re_\ts\equiv0$ and assume that $\tilde\e_\ts$ is i.i.d.\ with zero mean and covariance $\Sigma_{\tilde\e}$.\footnote{A measured disturbance $\w_{\ts}$with memory that is generated by a stable linear filter driven by i.i.d.\ noise is covered by augmenting $\state_\ts$ with the filter state.} We also assume that $\tilde\e_{\ts+1}$ is independent of $\sigma(\Fm_\ts,\comp_\ts)$, i.e., the randomization in \eqref{eq:probing} is independent of the future noise and disturbance.

\paragraph{Stability notion.} Under persistent noise the state cannot converge to zero, and stability is instead understood as boundedness of its second moments. We use the following stochastic counterpart of the Lyapunov decrease condition. \citep{chatterjee2014stability,craiu2015stability,pemantle1999moment}.

\begin{definition}[Stochastic Lyapunov condition]\label{df:geometric-drift} A radially unbounded function $W:\mathbb R^{\text{dim}(x)}\to[0,\infty)$ is a stochastic Lyapunov function for $\{\state_\ts\}$ with decay rate $\rho\in(0,1)$ and offset $\sigma\ge0$ if
\begin{equation}\label{eq:drift}
\ex\big[W(\state_{\ts+1})\mid \Fm_\ts\big]\le (1-\rho)\, W(\state_\ts)+\sigma\qquad\text{for all } \ts\ge0.
\end{equation}
\end{definition}

In words, if $W(\state_\ts)$ is viewed as the energy of the state, then on average over the next step at least a fraction $\rho$ of the current energy is dissipated, while at most an amount $\sigma$ is injected. The condition is imposed with respect to $\Fm_\ts$ and does not require $\{\state_\ts\}$ to be Markovian.

\begin{lemma}[Mean-square boundedness]\label{lem:ms-bound}
If \eqref{eq:drift} holds and $W(x)\ge m\|x\|_2^2$ for some $m>0$, then, for all $\ts\ge0$,
\begin{equation}
\ex\|\state_\ts\|_2^2\le\frac1m\Big[(1-\rho)^\ts\,\ex[W(\state_0)]+\frac{\sigma}{\rho}\Big].
\end{equation}
\end{lemma}
\begin{proof}
Taking expectations in \eqref{eq:drift} and iterating gives $\ex[W(\state_\ts)]\le(1-\rho)^\ts\ex[W(\state_0)]+\sigma\sum_{i=0}^{\ts-1}(1-\rho)^i\le(1-\rho)^\ts\ex[W(\state_0)]+\sigma/\rho$.
\end{proof}
The effect of the initial state thus decays geometrically, and the long-run mean-square size of the state is at most $\sigma/(m\rho)$. The two guarantees below differ in what enters the offset $\sigma$.

\begin{theorem}[Safety during learning]\label{thm:bounded-stability}
Let $\{\comp_\ts\}$ be any input sequence with $|\comp_\ts|\le\dmax$ such that $\tilde\e_{\ts+1}$ is independent of $\sigma(\Fm_\ts,\comp_\ts)$. Then $W(x)=x^\top Rx$, where $R\succ0$ solves $F^\top RF-R=-I$, is a stochastic Lyapunov function for \eqref{eq:ss} with
\begin{equation}
\label{eq:stability_safety}
   \rho=\frac{1}{2\lambda_{\max}(R)},\qquad
\sigma=\underbrace{\big(2\|F^\top R\beta\|_2^2+\beta^\top R\beta\big)\,\dmax^2}_{\text{complementary input}}+\underbrace{\operatorname{tr}\big(\gamma^\top R\gamma\,\Sigma_{\tilde\e}\big)}_{\text{noise}}. 
\end{equation}
Consequently, the resulting process $\state_{\ts}$ is mean-square bounded.
\end{theorem}

The proof is given in Appendix A. The result guarantees that the state remains mean-square bounded throughout parameter learning and controller updates, since   $|\comp_\ts|\le\dmax$ is always enforced. The user-specified limit $\dmax$, however, affects the size of the  guaranteed safety region through $\sigma$.

\paragraph{Performance with exact predictors.} Using the consistent estimator \eqref{eq:iv-estimate}, we achieve $\paraest_{\ks, N}\rightarrow \para_\ks$. We now show that in this limiting case, the complementary controller is itself stabilizing, so that the input part of the offset $\sigma$ in \eqref{eq:stability_safety} disappears. We consider no probing ($\tau=0$, so that $\comp_\ts=\comp_\ts^\star$) and add an input penalty to the control cost,
\begin{equation}\label{eq:cost-lambda}
\cost_\ts^\lambda(D_\ts):=\cost_\ts(D_\ts)+\lambda\|D_\ts\|_2^2,\qquad\lambda>0.
\end{equation}
The penalty is needed because $\cost_\ts$ alone does not penalize input energy, so its minimizer need not vanish as the state approaches the origin.

\begin{theorem}[Performance with exact predictors]\label{thm:issp}
Suppose $\paraest_\ks= \para_\ks$,  
$\paracov_\ks = 0$, $\tau=0$, and $\comp_\ts$ is the first element of a minimizer of \eqref{eq:cost-lambda} subject to $|\comp_{\ts+i}|\le\dmax$. Then there exists a finite horizon $\underline\horizon$ such that, for every $\horizon>\underline\horizon$, the closed loop \eqref{eq:ss} admits a stochastic Lyapunov function $W(x)\ge m\|x\|_2^2$ with decay rate $\rho'\in(0,1)$ and offset
\[
\sigma'=\big(L_0+m\big)\operatorname{tr}\big(\gamma^\top R\gamma\,\Sigma_{\tilde\e}\big),
\]
for some constant $m>0$, $L_0>0$, $\rho'$ and $\underline\horizon$, which are given in Appendix~B
\end{theorem}

In contrast to \eqref{eq:stability_safety}, the offset $\sigma'$ depends on the noise only. In the absence of noise, Lemma~\ref{lem:ms-bound} gives $\ex\|\state_\ts\|_2^2\le m^{-1}(1-\rho')^\ts\ex[W(\state_0)]$, i.e., the original equilibrium is exponentially stable in mean square, and with noise the residual scales with $\Sigma_{\tilde\e}$. 

In sum, while the controller updates its predictor from data, Theorem~\ref{thm:bounded-stability}
 guarantees that the state remains bounded in mean square throughout learning. In the limiting case with exactly identified parameters, Theorem~\ref{thm:issp} provides a stronger guarantee under a sufficiently long prediction horizon, recovering asymptotic stability of the original equilibrium in the absence of noise.

\section{Numerical experiments}

We now evaluate the proposed complementary control method in  \eqref{eq:probing} using the quadratic cost function \eqref{eq:cost-modified}. Doing this requires specifying input limit $\dmax$, prediction horizon $\horizon$ and probing tolerance $\tau$.

We consider an unstable ARX plant and a stabilizing PI controller, which is kept unchanged throughout the experiment. The ground-truth transfer function operators are
\[
G(q)=\frac{B(q)}{A(q)},\qquad
H(q)=\frac{1}{A(q)},\qquad
P(q)=\frac{0.3 q^{-1}}{1-0.2q^{-1}},\qquad
K(q)=\frac{0.186-0.18q^{-1}}{1-q^{-1}}
\]
where
\[
\begin{aligned}
A(q)=1-1.71q^{-1}+0.8195q^{-2}-0.113625 q^{-3} \quad \text{and} \quad
B(q)=0.05q^{-1}+0.03q^{-2}.
\end{aligned}
\]
The noise \(\e_\ts\) is zero-mean white noise with standard deviation \(0.02\). The measured disturbance is generated by:
$$\w_\ts = 0.4\sin(2\pi f_w T_s t) + v_t, \quad f_w = 10\,\mathrm{Hz}, \qquad v_t \overset{\text{i.i.d.}}{\sim} \mathcal{N}(0, 0.1^2)$$
and sampling period is \(T_s=0.01\,\mathrm{s}\).

For the regressor \eqref{eq:predictor}, we use window lengths \(n_c=7\), \(n_w=5\), and \(n_d=6\) for the signals $\ctrerr_{1:\ts}$,$\w_{1:\ts}$ and $\comp_{0:\ts-1}$, respectively.  To take into account the spectral properties of the signals $\ctrerr_\ts$ and $\w_\ts$, we extend the regressor $\regressor_{\ts, \ks}$ to include a Fourier basis expansion \citep{hyndman2014forecasting}. 
The complementary controller uses input limit $\dmax=1$, horizon $\horizon=10$ steps, and probing tolerance $\tau=0.5\%$. 

The experiment proceeds as follows:
\begin{itemize}
    \item Initialization of predictors: Inaccurate nominal predictors with large error covariances are used such that:
\[\hat\ctrerr_{\ts+\ks} = \regressor_{\ts,\ks}^\top \paraest^0_\ks = \ctrerr_{\ts} - 0.01\comp_{\ts+\ks-1},\qquad \paracov^0_{\ks} = I,\qquad \ks=1,\dots,\horizon.\]
    \item Learning: After every batch of $250$ samples, $\paraest_\ks$ is updated by \eqref{eq:iv-estimate}, the new samples are incorporated into \(\hat{S}_\ks\),  \(\hat{V}_{\ks}\) is recomputed using the new estimates with bandwidth $L=15$, and the covariance matrix $\paracov_\ks$ is updated.
\end{itemize}

\begin{figure}
    \centering
    \includegraphics[width=0.95\linewidth]{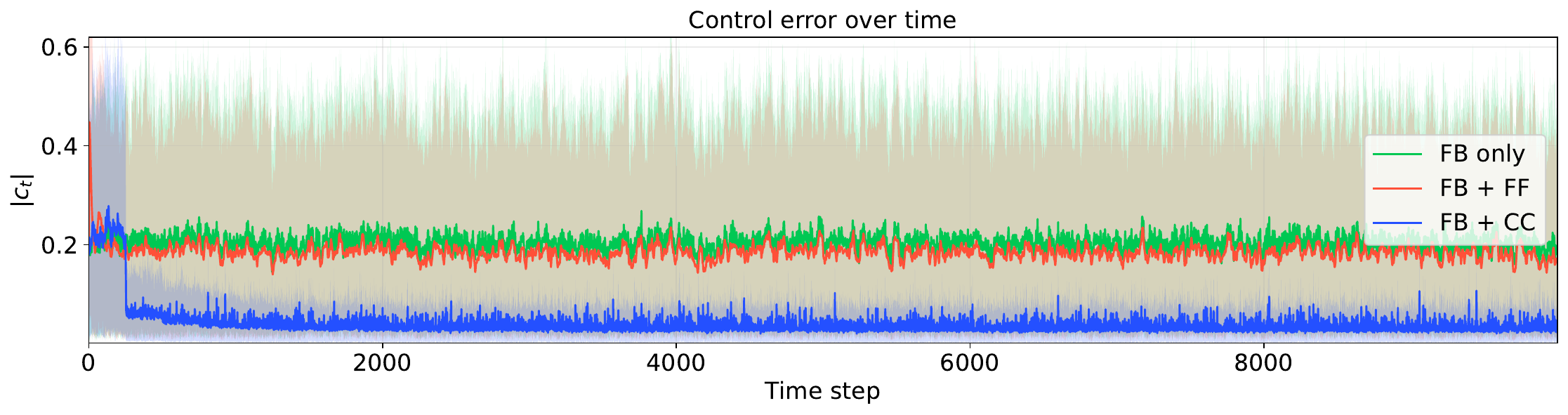}
    \caption{Magnitude of control error $\ctrerr_{\ts}$ using feedback (FB) controller alone, with the data-driven complementary controller (FB+CC),  and with an ideal feedforward compensator (FB + FF): \(\comp_\ts=-\frac{P(q)}{G(q)}\w_\ts\) using the true transfer function operators. Solid lines show the mean over time, and shaded areas show the 5\%–95\% quantiles over 100 Monte Carlo simulations.}
    \label{fig:ctr-error}
    \vspace{-1em}
\end{figure}
\begin{figure}[!ht]
    \centering
    \includegraphics[width=0.85\linewidth]{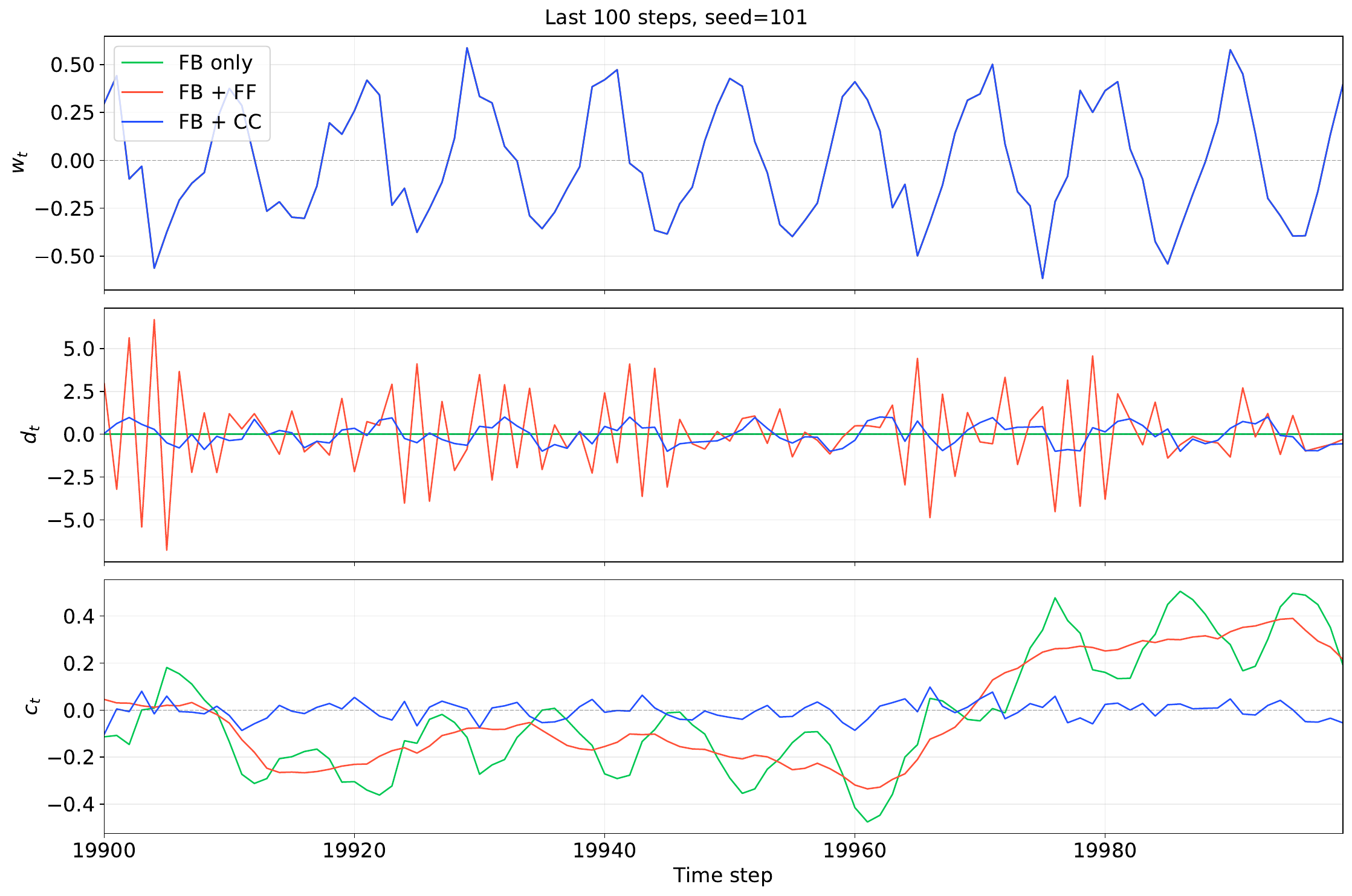}
    \caption{Last 100 steps of a simulation. From top to bottom: measured disturbance $\w_\ts$, complementary input $\comp_\ts$ from the data-driven method and the ideal feedforward compensator, and, finally, control errors $\ctrerr_\ts$.}
    \label{fig:trajectory}
    \vspace{-1em}
\end{figure}

Figure \ref{fig:ctr-error} shows that the proposed method learns an effective model quickly: after the first batch update, the average magnitude of control error is roughly half compared to that with nominal feedback control alone, and the 5\%–95\% band is much narrower. Note that no model of $G$, $P$ or $H$ was used: the rejection of the disturbance and the reduction of the overall control errors were learned entirely from closed-loop data, while the PI loop remained in operation. The mean error keeps decreasing slightly, reflecting the continued improvement of the estimates $\paraest_\ks$, which is only mildly visible in this figure. 

Figure \ref{fig:trajectory} takes a closer look at a single run with the time-varying disturbance $\w_{\ts}$. The ideal feedforward compensator reacts quickly to reject the disturbance. In contrast, the data-driven complementary input aims to reduce the overall control error, and achieves the goal even while probing the nominal feedback system. Since it uses the past control errors, it attenuates the noise-induced part of $\ctrerr_\ts$ as well, which a feedforward compensator from $\w_{\ts}$ cannot do.

\section{Conclusion}
We addressed the problem of improving closed-loop performance while retaining the in-service feedback controller. We developed a complementary controller that learns from operational closed-loop data. It uses direct multi-step predictions, which are estimated consistently by probing the system under a tolerance constraint. We also analyzed the stability of the resulting closed-loop system during adaptive rejection of disturbances and reduction of overall control errors. In our experiments, the data-driven method  substantially lowered the control error as compared to the nominal feedback system or feedback with ideal feedforward compensation.

\newpage

\bibliography{ref}

\end{document}


\maketitle
\appendix
\section{Proof of Theorem 6}\label{app:thm-safety}
We first consider a bounded signal $|\comp_\ts|\le \dmax$, and since $F$ is Schur stable, define Lyapunov candidate as follows:
 \[W_1(x):=x^\top Rx,\quad \text{ where }\quad F^\top RF-R=-I, R\succ0.\]

Let $\bar \state_{\ts+1} := F\state_\ts +\beta \comp_\ts$,
\begin{equation}\label{eq:exp-drift}
\begin{split}\ex _{\ts}[
&W_1(\state_{\ts+1})] - W_1(\state_\ts)\\
&= \ex_\ts[\bar \state_{\ts+1}^\top R \bar \state_{\ts+1}] + 2\ex_\ts [\bar \state_{\ts+1}^\top R\gamma\Tilde{\e}_{\ts+1}]
+ \ex_\ts[\Tilde{\e}_{\ts+1}^\top\gamma^\top R\gamma\Tilde{\e}_{\ts+1}] - \state_\ts^\top R \state_\ts \\
& = \ex_\ts[\bar \state_{\ts+1}^\top R\bar \state_{\ts+1}]-\state_\ts^\top R\state_\ts+ \text{tr}\{\gamma^\top R\gamma\Sigma_{\tilde{\e}}\}
\end{split}
\end{equation}
    where 
    \[\ex_\ts[\bar \state_{\ts+1}^\top R\gamma \Tilde{\e}_{\ts+1}] = 0,\quad \ex_\ts[\Tilde{\e}_{\ts+1}^\top\gamma^\top R\gamma\Tilde{\e}_{\ts+1}] = \text{tr}\{\gamma^\top R\gamma\Sigma_{\tilde{\e}}\}.\]

Extend the $\bar \state_{\ts+1}$, 
\[\begin{split}
    \bar \state_{\ts+1} ^\top R\bar \state_{\ts+1}-\state_{\ts}^\top R\state_{\ts} &= (F\state_{\ts}+\beta \comp_\ts)^\top R(F\state_{\ts} + \beta \comp_\ts) - \state_{\ts}^\top R \state_{\ts}\\
    & =\state_{\ts}^\top(F^\top RF -R)\state_{\ts} + 2\state_{\ts}^\top F^\top R\beta \comp_\ts + \beta^\top R\beta \comp_\ts^2\\
    & = -\|\state_{\ts}\|_2^2 + 2\state_{\ts}^\top F^\top R\beta \comp_\ts + \beta^\top R\beta \comp_\ts^2\\
\end{split}\]
For cross term, first apply Cauchy–Schwarz inequality, then apply Young inequality
\begin{equation}\label{eq:cross-in-mean}
    \begin{split}
    \state_{\ts}^\top F^\top R\beta \comp_\ts & \le \|\state_{\ts}\|_2\|F^\top R\beta\|_2|\comp_\ts| \\
    &\le \frac14 \|\state_{\ts}\|_2^2 + \|F^\top R\beta\|_2^2\comp_\ts^2
\end{split}\end{equation}
Taking the conditional expectation and substituting into \eqref{eq:exp-drift}
\begin{equation}
\begin{split}
\ex_{\ts}[W_1(\state_{\ts+1})]-\state_{\ts}^\top R\state_{\ts} 
&\le -\frac12\|\state_{\ts}\|_2^2 + (2\|F^\top R\beta \|_2^2+\beta^\top R\beta)\ex_\ts[\comp_\ts^2]+\text{tr}\{\gamma^\top R\gamma\Sigma_{\tilde{\e}}\}\\
&\le-\frac12\|\state_{\ts}\|_2^2 +\underbrace{\left(2\|F^\top R\beta\|_2^2+\beta^\top R\beta\right)\dmax^2 +\text{tr}\{\gamma^\top R\gamma\Sigma_{\tilde{\e}}\}}_{\text{const.}}\label{eq:ex-drift}
\end{split}
\end{equation}

Since \(W_1(\state_\ts)\le\lambda_{\max}(R)\|\state_\ts\|_2^2\), it follows that
\[
\ex_\ts[W_1(\state_{\ts+1})]
\le
\left(1-\frac{1}{2\lambda_{\max}(R)}\right)W_1(\state_\ts)+\left(2\|F^\top R\beta\|_2^2+\beta^\top R\beta\right)\dmax^2 +\text{tr}\{\gamma^\top R\gamma\Sigma_{\tilde{\e}}\}.
\]
Since $R= I+F^\top R F \succeq I$, we have $\lambda_{\max}(R)\ge 1$, so that $\rho:=1/(2\lambda_{\max}(R))\in(0,\frac12)$. Thus, Definition 4 holds. Similarly, we also have $\lambda_{\min}(R)\ge 1$ The mean-square bound follows from Lemma~5 with $m=1$, since $W_1(x)\ge\|x\|_2^2$.

\section{Proof of Theorem 7}\label{app:thm-performance}

Suppose that \(\tau=0\) and \(\hat{\para}_\ks=\para_\ks, \paracov_\ks = 0\) for \(\ks=1,\ldots,\horizon\). Under these assumptions, the closed-loop state process \(\{\state_\ts\}\) is Markovian. The MPC value function for a prediction horizon of \(h\) is given by:
\begin{equation}\label{eq:mpc}
\begin{aligned}
V(\state_\ts) := \min_{D_\ts}\quad
& \underbrace{
    \sum_{i=0}^{\horizon-1}
    \ell\bigl(\hat x_{\ts+i|\ts},\,\comp_{\ts+i}\bigr)
  }_{\cost_\ts^\lambda(D_\ts)}
\\
\text{s.t.}\quad
& \hat x_{\ts+i+1|\ts}
  = F\hat x_{\ts+i|\ts} + \beta\comp_{\ts+i},
  && i=0,\dots,\horizon-1, \\
& |\comp_{\ts+i}| \le \dmax,
  && i=0,\dots,\horizon-1, \\
& \hat x_{\ts|\ts} = \state_\ts.
\end{aligned}
\end{equation}
where the stage cost is
\[
\ell(x,\comp):=q(x,\comp)+\lambda \comp^2,\qquad \lambda>0,
\]
with $q(x,d)=[x^\top\ \comp]\,Q\,[x^\top\ \comp]^\top$, $Q\succeq0$, a positive semidefinite quadratic form. Under the exact-predictor assumption, \eqref{eq:mpc} is an equivalent state-space formulation of the MPC problem considered in the main paper. The applied input is $\comp^\star_{\ts}(\state_\ts)$, the first element of an optimal sequence $D_\ts^\star(\state_\ts)$.

Define the Lyapunov candidate
\[W_2(x) := V(x) + m x^\top R x\]
for some $m>0$.

According to \eqref{eq:mpc}, zero is always admissible for all $\horizon \ge 1$
\begin{equation}\label{eq:a2-thm-1}
\begin{aligned}
V(x)
&\le\sum_{i=0}^{\horizon-1}\ell(F^ix,0)\\
& = \sum_{i=0}^{\horizon-1}\underbrace{\ell(z_i,0)}_{z_i:=F^ix/\|F^ix\|_2,\;\|z_i\|_2=1}\|F^ix\|_2^2\\
&\le\left(\max_{\|z\|_2=1}\ell(z,0)\right)\sum_{i=0}^{\horizon-1}\|F^ix\|_2^2\\
&=\left(\max_{\|z\|_2=1}\ell(z,0)\right)\left(x^\top Rx-(F^\horizon x)^\top R(F^\horizon x)\right)\\
&\le\left(\max_{\|z\|_2=1}\ell(z,0)\right)x^\top Rx\\
&\le M\|x\|_2^2.
\end{aligned}
\end{equation}
where
\[
M:=\lambda_{\max}(R)L_0,\qquad L_0 :=\max_{\|z\|_2=1}\ell(z,0).
\]

Moreover, choose $
m \in (0
,\frac{\lambda}{\left(2\|F^\top R\beta\|_2^2+\beta^\top R\beta\right)})$, similar to \eqref{eq:cross-in-mean}
\begin{equation}\label{eq:a3-thm-1}
\begin{aligned}
&m\big[(Fx+\beta \comp)^\top R(Fx+\beta \comp)-x^\top Rx\big]\\
&\quad\le-\frac{m}{2}\|x\|_2^2
+m\left(2\|F^\top R\beta\|_2^2+\beta^\top R\beta\right)\comp^2\\
&\quad\le-\frac{m}{2}\|x\|_2^2+\ell(x,\comp).
\end{aligned}
\end{equation}

Under\eqref{eq:a2-thm-1} and \eqref{eq:a3-thm-1} apply \cite{kohler2023stability}~Theorem 1:
\begin{equation}\label{eq:kohler}
W_2(\bar \state_{\ts+1})-W_2(\state_\ts)
\le -\frac{m}{2}\alpha_\horizon\|\state_\ts\|_2^2\end{equation}
where 

\[\bar \state_{\ts+1}:= F\state_\ts + \beta \comp_\ts^\star(\state_\ts),\qquad \alpha_\horizon
=
1-\frac{4M\bigl(M+m\lambda_{\max}(R)\bigr)}
{m^2(\horizon-1)}.
\]

In other words, $0<\alpha_h\le 1$ if and only if
\[\horizon>\underline{\horizon}:=1+4M\big(M+m\lambda_{\max}(R)\big)/m^2\]

Conditionally on \(\state_\ts = \state\), the deviation of \(\state_{\ts+1}\) from \(\bar \state_{\ts+1}\) is the zero-mean innovation \(\gamma\tilde \e_{\ts+1}\). The optimal input sequence at \(\bar \state_{\ts+1}\) remains feasible at \(\state_{\ts+1}\), so evaluating the quadratic cost along this sequence and applying \eqref{eq:a2-thm-1} gives
\begin{equation}\label{eq:suboptimal}
    \begin{aligned}
        \ex[W_2(\state_{\ts+1})\mid \state_\ts = \state] - W_2(\bar \state_{\ts+1})&=\ex\big[V(\bar \state_{\ts+1}+\gamma \tilde{\e}_{\ts+1})\mid \state_\ts = \state\big] - V(\bar \state_{\ts+1}) \\&
           +\ex\big[m(\bar \state_{\ts+1}+\gamma \tilde{\e}_{\ts+1})^\top R(\bar \state_{\ts+1}+\gamma \tilde{\e}_{\ts+1})\mid \state_\ts=\state\big]  - m \bar \state_{\ts+1}^\top R \bar \state_{\ts+1}\\
           &\le \ex[\cost_{\ts+1}^\lambda(\bar \state_{\ts+1}+\gamma \tilde{\e}_{\ts+1},D^\star_{\ts+1}(\bar \state_{\ts+1})) \mid \state_\ts = x] - \cost_{\ts+1}^\lambda(\bar \state_{\ts+1},D^\star_{\ts+1}(\bar \state_{\ts+1}))\\& + m\text{tr}\{\gamma^\top R\gamma\Sigma_{\tilde{\e}}\}\\
           &=\ex [\cost_{\ts+1}^\lambda(\gamma \tilde \e_\ts,0)\mid \state_\ts=x] + m \text{tr}\{\gamma^\top R\gamma\Sigma_{\tilde{\e}}\}\\
           &= (L_0 + m)\text{tr}\{\gamma^\top R \gamma\Sigma_{\tilde{\e}}\}:=\sigma^\prime.
    \end{aligned}
\end{equation}
Using \eqref{eq:kohler} and \eqref{eq:suboptimal}, we have the following:
\begin{equation}
\begin{split}
           \ex [W_2(\state_{\ts+1})\mid \state_\ts = \state] - W_2(\state) &=W_2(\bar \state_{\ts+1})-W_2(\state) + \ex[W_2(\state_{\ts+1})\mid \state_\ts = \state] - W_2(\bar \state_{\ts+1})
           \\&\le -\frac{m}{2}\alpha_\horizon\|x\|_2^2+\sigma^\prime
           \\& \le -\rho^\prime W_2(\state) + \sigma^\prime
\end{split}
\end{equation}
where 
\[\rho^\prime := \frac{m\alpha_h}{2(M+m\lambda_{\max}(R))},\qquad 0 <\rho^\prime \le \frac12 \alpha_h \le \frac12\]
since $M+m\lambda_{\max}(R) \ge m$.

\bibliography{ref}

%% file: macro.tex
\newcommand{\ts}{t}
\newcommand{\horizon}{h}
\newcommand{\ks}{k}
\newcommand{\comp}{d}
\newcommand{\compiv}{\zeta}
\newcommand{\instrument}{z}
\newcommand{\regressor}{\phi}
\newcommand{\history}{g}
\newcommand{\y}{y}
\newcommand{\ctrerr}{c}

\newcommand{\re}{r}
\newcommand{\ctrout}{u}
\newcommand{\w}{w}
\newcommand{\dmax}{\overline \comp}
\newcommand{\e}{e}
\newcommand{\ex}{\mathbb E}

\newcommand{\cost}{\mathcal{J}}
\newcommand{\para}{\eta}
\newcommand{\paraest}{\hat\para}
\newcommand{\paracov}{P}
\newcommand{\prederr}{\varepsilon}

\newcommand{\Fm}{\mathcal F}
\newcommand{\moment}{f}

\newcommand{\cov}{\mathbb{V}}

\newcommand{\state}{x}

%% file: blockdiagram.tex
\begin{tikzpicture}[thick]

\coordinate (r)     at (-2.,0);
\coordinate (sum1c) at (0,0);
\coordinate (Kc)    at (2.3,0);
\coordinate (sum2c) at (4.8,0);
\coordinate (Gc)    at (7.1,0);
\coordinate (sum3c) at (9.8,0);

\coordinate (d) at (4.8, 2.1);
\coordinate (Hc)    at (9.8,-1.8);
\coordinate (ein)   at (8.2,-1.8);   

\coordinate (Pc) at (9.8, 1.8);
\coordinate (w) at (9.8, 3.3);

\coordinate (ytap)  at (12.0,0);
\coordinate (yout)  at (13.2,0);

\coordinate (fbdown) at (12.0,-2.55);
\coordinate (fbleft) at (0.0,-2.55);

\coordinate (rtap) at (-0.85,0);
\coordinate (utap) at (3.55,0);

\coordinate (yup)  at (12.0,3.10);
\coordinate (ymid) at (4.8,3.10);

\node[draw,circle,minimum size=5mm] (sum1) at (sum1c) {};
\node[draw,rectangle,minimum width=1.5cm,minimum height=0.9cm] (K) at (Kc) {$K$};
\node[draw,circle,minimum size=5mm] (sum2) at (sum2c) {};
\node[draw,rectangle,minimum width=1.5cm,minimum height=0.9cm] (G) at (Gc) {$G$};
\node[draw,circle,minimum size=5mm] (sum3) at (sum3c) {};
\node[draw,rectangle,minimum width=1.5cm,minimum height=0.9cm] (H) at (Hc) {$H$};
\node[draw,rectangle,minimum width=1.5cm,minimum height=0.9cm] (P) at (Pc) {$P$};

\node at (-0.18, 0.18) {\small $+$};
\node at (-0.18,-0.18) {\small $-$};

\node at (4.62,0.18) {\small $+$};
\node at (4.62,-0.18) {\small $+$};

\node at (9.62,0.18) {\small $+$};
\node at (9.62,-0.18) {\small $+$};

\draw[->] (r) -- node[above] {$r$} (sum1);
\draw[->] (sum1) -- (K);
\draw[->] (K) -- node[above] {$u$} (sum2);
\draw[->] (sum2) -- (G);
\draw[->] (G) -- node[above] {} (sum3);

\draw[->] (d) -- node[right,text=red] {$d$} (sum2);
\draw[->] (w) -- node[right] {$w$} (P.north);
\draw[->] (P.south) -- (sum3);

\draw[->] (ein) -- node[above] {$e$} (H.west);
\draw[->] (H.north) -- (sum3.south);

\draw[-] (sum3) -- node[above] {$y$} (ytap);
\fill (ytap) circle (1.2pt);
\draw[->] (ytap) -- (yout);

\draw (ytap) -- (fbdown);
\draw (fbdown) -- (fbleft);
\draw[->] (fbleft)  -- (sum1.south);




\end{tikzpicture}